\documentclass[preprint,12pt]{elsarticle}

\usepackage[english]{babel}
\usepackage[utf8]{inputenc}
\usepackage[T1]{fontenc}
\usepackage[svgnames]{xcolor} 
\usepackage{float}
\usepackage{multirow}
\usepackage{graphicx} 
\usepackage{wrapfig}
\usepackage{subfig}
\usepackage{amsmath,bm} 
\usepackage{amssymb}
\usepackage{nicefrac} 
\usepackage{siunitx} 
\usepackage{comment}
\usepackage{stmaryrd}
\usepackage{algorithm}
\usepackage{algpseudocode}
\usepackage{booktabs}
\usepackage{tikz}
\usetikzlibrary{arrows.meta}
\usepackage{lmodern}

\graphicspath{{figs/}}

\journal{}
\date{\today}

\makeatletter
\def\ps@pprintTitle{%
  \let\@oddhead\@empty
  \let\@evenhead\@empty
  \let\@oddfoot\@empty
  \let\@evenfoot\@empty
}
\makeatother

\usepackage[hidelinks]{hyperref}
\begin{document}

\begin{frontmatter}

\title{A variational quantum eigensolver for electromagnetic modes
in cold-plasma-filled waveguides}

\author[inst1]{J. M. Sánchez Melián\corref{cor1}}
\ead{juan.sanchez@bsc.es}
\author[inst2]{G. Amor Roca}
\author[inst1,inst3]{M. J. Mantsinen}
\author[inst4]{E. Cabrera}

\cortext[cor1]{Corresponding author}

\affiliation[inst1]{
  organization={Barcelona Supercomputing Center},
  city={Barcelona},
  country={Spain}
}

\affiliation[inst2]{
  organization={Universitat Politècnica de Catalunya},
  city={Barcelona},
  country={Spain}
}

\affiliation[inst3]{
  organization={ICREA},
  city={Barcelona},
  country={Spain}
}

\affiliation[inst4]{
  organization={Universitat Aut{\`o}noma de Barcelona},
  city={Barcelona},
  country={Spain}
}

\begin{abstract}
We develop a variational quantum eigensolver (VQE) formulation for electromagnetic cutoff modes in cold, magnetized, inhomogeneous plasmas: the
eigenmodes at which the propagation constant along the guide
vanishes, marking the transition from propagating to evanescent
waves. For ordinary (O) modes the electron density enters as a position-diagonal potential.
For extraordinary (X) modes we keep the full inverse transverse dielectric
tensor, derive the boundary condition at a conducting wall, and
obtain a Hermitian operator whose frequency-dependent coefficients
make the eigenproblem nonlinear. Because the X-mode operator depends on the frequency being sought, we
guess a frequency, compute the corresponding eigenvalue with VQE, and
repeatedly halve an interval known to contain the solution until the
eigenvalue and the guessed frequency agree. In noiseless statevector simulations with a
Gaussian density profile, VQE frequencies match the discrete classical references to
within $6\times10^{-4}\%$ for the first three O and X modes. Field residuals for those modes are at most $0.93\%$ and $0.75\%$,
respectively, and at most $1.9\%$ throughout the scans. The results establish the accuracy and convergence requirements of the formulation in ideal statevector simulations, while finite-shot measurement costs, hardware noise and computational resource scaling remain to be assessed.
\end{abstract}

\begin{keyword}
variational quantum eigensolver \sep
cold plasma \sep
waveguide modes \sep
ordinary and extraordinary modes \sep
nonlinear eigenvalue problem
\end{keyword}

\end{frontmatter}

\section{Introduction}
\label{sec:introduction}

Quantum computing offers alternative approaches to problems
whose computational cost limits classical simulation.
Its application to computational physics is of interest not only in the context of potential quantum advantage, but also as a means of investigating how variational algorithms behave for increasingly complex physical operators. Any computational advantage depends on the problem: preparing the
quantum state, extracting results by measurement, optimizing the
circuit parameters and coping with hardware noise all add costs
that can outweigh the savings offered by the algorithm
\cite{nielsen2010quantum, harrow2009quantum,cerezo2021variational}.

Plasma makes up more than $99\%$ of the visible matter in the
universe, and electromagnetic wave propagation through it
underlies applications from radio communication and satellite
navigation to astrophysical observation and the heating and
diagnosis of fusion plasmas
\cite{stix1992waves,swanson2003plasma}.
This work explores quantum methods for computing the wave
spectra of such media \cite{dodin2021applications}; it addresses
a simplified wave eigenproblem in a bounded geometry rather
than a simulation of a complete device.

Plasma-filled waveguides provide a controlled setting for studying how
material response and conducting boundaries determine electromagnetic
spectra and field structure. In an empty guide the modes are fixed by
the geometry alone. In a guide filled with a magnetized plasma they
also depend on the electron density and, for polarizations with an
electric field perpendicular to the magnetic field, on the field
strength. Spatial inhomogeneity modifies the mode profiles, anisotropy
couples field components, and frequency dispersion can make the
eigenvalue problem nonlinear. None of these effects arises in the
vacuum problem.

We focus on cutoff modes: the electromagnetic eigenmodes of the
plasma-filled guide evaluated at cutoff, where the propagation
constant along the guide, $k_z$, vanishes. Cutoffs are of
fundamental importance in magnetized-plasma wave physics because
they mark the transition between propagating and evanescent wave
behaviour, and thereby govern wave accessibility, reflection and
mode conversion. Cutoff modes
also provide a well-defined eigenvalue problem that retains the
cold-plasma dielectric response and its spatial inhomogeneity,
while removing the propagation constant as a further unknown.
Solving them is therefore a useful first step toward quantum
algorithms for more general plasma-wave propagation problems. Classical approaches discretize the governing equations
using finite differences or finite elements and solve
the resulting matrix eigenproblems
\cite{leveque2007finite,monk2003finite}. The variational quantum eigensolver (VQE) estimates
eigenvalues by optimizing a parameterized quantum state
through a classical optimization loop
\cite{mcclean2016theory}.
Ewe et al.\ combined a variational quantum algorithm
with finite-difference discretization to calculate
hollow metallic waveguide modes
\cite{ewe2022waveguide}. Subsequent studies have extended and benchmarked this approach \cite{Emanuel_paper1, Emanuel_paper2, Emanuel_paper3}. Quantum algorithms have also
been developed for cold-plasma wave dynamics, including
quantum signal processing approaches
\cite{novikau2022qsp}.

Here, we extend the vacuum waveguide variational formulation
to ordinary (O) and extraordinary (X) cutoff modes in a
rectangular waveguide within the cold, collisionless plasma
approximation. For O modes, we incorporate the spatially
varying electron density through a position-diagonal
potential. For X modes, we retain the full transverse inverse
dielectric tensor and couple the variational eigenvalue
calculation to a frequency-consistency search. We assess
both formulations against discrete classical solutions,
including the vacuum TM limit of the O-mode problem,
and evaluate frequency errors and field residuals separately.
Ideal statevector simulations establish the accuracy and
limitations of the formulation, providing a basis for
subsequent resource and sampling studies.

The remainder of the paper is organized as follows.
Sec.~\ref{sec:physical_model} sets out the geometry and
cold-plasma assumptions and derives the O- and X-mode
eigenvalue problems, including the condition at a conducting
wall. Sec.~\ref{sec:algorithm} describes the finite-difference
discretization and qubit encoding, the inner variational solve,
the acceptance criteria applied to the O modes and the
frequency-consistency search required for the X modes.
Sec.\ref{sec:results} reports the reference solutions and the vacuum limit, the O modes of a
Gaussian density profile, the X modes with self-consistent frequencies, and
the scaling of the errors with grid size. Sec.\ref{sec:discussion} examines the scope and
limitations of the formulation, including the multistart behaviour underlying
each reported state, and Sec.\ref{sec:conclusions} summarizes the main findings.

\section{Physical model, problem definition and theoretical background}
\label{sec:physical_model}

\subsection{Geometry and plasma assumptions}

We consider a straight waveguide with cross-section
$\Omega=(0,L_x)\times(0,L_y)$, where $L_x=15$ mm and
$L_y=10$ mm, and perfectly conducting lateral walls. The
$z$ axis follows the guide and the equilibrium magnetic field
is $\mathbf B_0=B_0\hat{\mathbf z}$. Fields have the dependence
$\mathbf F(x,y,z,t)=\operatorname{Re}\{\mathbf F(x,y)
\exp[i\omega t-ik_z z]\}$. A mode propagates along the guide
while $k_z^2>0$ and is evanescent while $k_z^2<0$; we seek the
cutoff solutions, at which $k_z=0$, not the full dispersion
relation at finite $k_z$. At cutoff the fields do not vary
along $z$ and, because $\mathbf B_0$ is parallel to the guide,
they separate into an ordinary polarization carried by $E_z$
and an extraordinary polarization carried by $H_z$, derived
below. We take $\mu=\mu_0$, where $\mu_0$ is the vacuum permeability, so the wave magnetic flux density and field
strength satisfy $\mathbf B=\mu_0\mathbf H$. Using $B_z$ or
$H_z$ as the scalar X-mode field therefore gives the same
normalized eigenproblem.
The wall condition is
$\mathbf n\times\mathbf E=0$, with $\mathbf n$ the outward
normal to $\partial\Omega$.

The plasma is described by a linear, cold, collisionless
 electron response about a stationary equilibrium. Electron pressure,
collisional damping and equilibrium flow are neglected.
Ions provide a fixed neutralizing background; their wave
response is omitted. The electron density $N_e(x,y)$ is
prescribed, independent of $z$, and is not evolved by the
wave calculation. We define
\begin{equation}
\omega_p^2(x,y)=\frac{e^2N_e(x,y)}{m_e\varepsilon_0},
\qquad \omega_c=\frac{eB_0}{m_e},
\label{eq:plasma_frequencies}
\end{equation}
where $e>0$ and $m_e$ are the elementary charge and electron
mass. The Gaussian profile used in the plasma calculations is
\begin{equation}
N_e(x,y)=N_0\exp\left[
-\frac{(x-L_x/2)^2}{2(L_x/4)^2}
-\frac{(y-L_y/2)^2}{2(L_y/4)^2}
\right].
\label{eq:density}
\end{equation}

For the stated time convention, the relative dielectric tensor is
\begin{equation}
\boldsymbol\varepsilon_r=
\begin{pmatrix}S&-iD&0\\iD&S&0\\0&0&P\end{pmatrix},
\quad
P=1-\frac{\omega_p^2}{\omega^2},\quad
S=1-\frac{\omega_p^2}{\omega^2-\omega_c^2},\quad
D=\frac{\omega_c\omega_p^2}{\omega(\omega^2-\omega_c^2)}.
\label{eq:dielectric}
\end{equation}
At $k_z=0$, the axial alignment of
$\mathbf B_0$ and the block structure of
$\boldsymbol\varepsilon_r$ separate Maxwell's equations into
an O sector with $\mathbf E=E_z\hat{\mathbf z}$ and transverse
$\mathbf H$, and an X sector with
$\mathbf H=H_z\hat{\mathbf z}$ and transverse $\mathbf E$.
Equivalently, the two closed component sets are
$(E_z,B_x,B_y)$ and $(B_z,E_x,E_y)$, respectively.
This separation remains valid for the prescribed transverse
density variation. It does not generally hold for oblique
magnetic fields or nonzero $k_z$. Vacuum TM and TE modes
are the respective zero-density limits of these sectors,
not general synonyms for O and X polarizations.

\subsection{Ordinary-mode equation}

With the plasma current included in the dielectric response,
Maxwell's curl equations read
\begin{equation}
\nabla\times\mathbf E=-i\omega\mu_0\mathbf H,
\qquad
\nabla\times\mathbf H=i\omega\varepsilon_0
\boldsymbol\varepsilon_r\mathbf E.
\label{eq:maxwell_curls}
\end{equation}
For $\psi_{\mathrm O}=E_z$ and $\partial_z=0$, eliminating
$\mathbf H$ gives
$-\nabla_\perp^2\psi_{\mathrm O}
=(\omega^2/c^2)P\psi_{\mathrm O}$, where
$\nabla_\perp=(\partial_x,\partial_y)^T$ and
$c=(\mu_0\varepsilon_0)^{-1/2}$. Substitution of $P$ yields
\begin{equation}
\left[-\nabla_\perp^2+\frac{\omega_p^2(x,y)}{c^2}\right]
\psi_{\mathrm O}=\frac{\omega^2}{c^2}\psi_{\mathrm O}.
\label{eq:ordinary_operator}
\end{equation}
Since $E_z$ is tangential to each lateral wall, the conducting
boundary imposes $\psi_{\mathrm O}=0$ on $\partial\Omega$.
At zero density, Eq.~\eqref{eq:ordinary_operator}
reduces to the Helmholtz equation
$-\nabla_\perp^2\psi_{\mathrm O}=(\omega^2/c^2)\psi_{\mathrm O}$
with $\psi_{\mathrm O}=0$ on $\partial\Omega$. This is the
eigenproblem of the empty guide at cutoff for transverse magnetic
(TM) modes, which have $E_z\neq0$ and $H_z=0$, so that the
magnetic field lies entirely in the cross-section. Its solutions
on the rectangular cross-section are
\begin{equation}
\psi_{\mathrm O}^{mn}=\sin\frac{m\pi x}{L_x}\sin\frac{n\pi y}{L_y},
\qquad
f_{mn}^{\rm vac}=\frac{c}{2}
\sqrt{\left(\frac{m}{L_x}\right)^2+
      \left(\frac{n}{L_y}\right)^2},
\qquad m,n\geq1,
\label{eq:vacuum_tm}
\end{equation}
with transverse magnetic field
$\mathbf H_\perp=(i/\omega\mu_0)(\partial_yE_z,-\partial_xE_z)^T$
from Faraday's law. These modes are the base case against which
the plasma results are interpreted. The three lowest, TM$_{11}$,
TM$_{21}$ and TM$_{12}$, are shown in the top row of
Fig.~\ref{fig:vacuum_fields}. $E_z$ vanishes on every wall.
Because $\mathbf H_\perp$ is tangent to the contours of $E_z$,
the magnetic field circulates around each extremum of $E_z$ and runs
parallel to the walls. 

\subsection{Extraordinary-mode equation}

\begin{figure}[htbp]
  \centering
  \includegraphics[width=\linewidth]{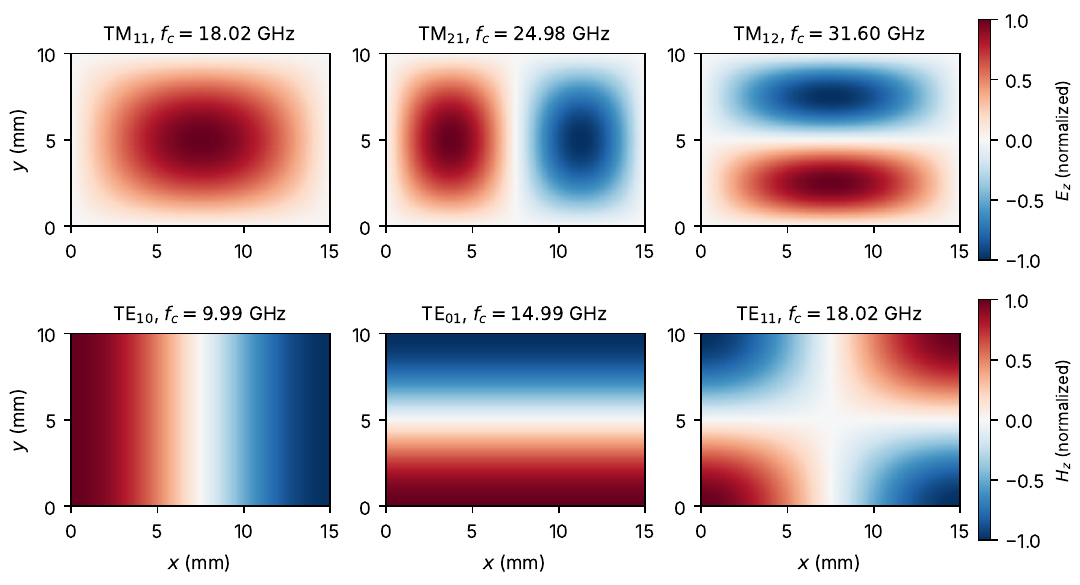}
  \caption{Analytical vacuum cutoff modes of the $15\times10$ mm
  waveguide. Top: $E_z$ of the TM modes. Bottom: $H_z$ of the TE
  modes. Fields are normalized to unit maximum, with arbitrary
  global sign.}
  \label{fig:vacuum_fields}
\end{figure}

For $\psi_{\mathrm X}=H_z$, define the transverse rotation
\begin{equation}
J=\begin{pmatrix}0&-1\\1&0\end{pmatrix},
\qquad
\boldsymbol\varepsilon_\perp=
\begin{pmatrix}S&-iD\\iD&S\end{pmatrix}.
\end{equation}
Because $\nabla\times(\psi_{\mathrm X}\hat{\mathbf z})
=-J\nabla_\perp\psi_{\mathrm X}$, Ampere's law gives
\begin{equation}
\mathbf E_\perp=\frac{i}{\omega\varepsilon_0}
\boldsymbol\varepsilon_\perp^{-1}J\nabla_\perp\psi_{\mathrm X}.
\label{eq:x_electric_reconstruction}
\end{equation}
Taking the axial component of Faraday's law then yields
\begin{equation}
-\nabla_\perp\cdot\left[A(x,y;\omega)
\nabla_\perp\psi_{\mathrm X}\right]
=\frac{\omega^2}{c^2}\psi_{\mathrm X},
\qquad
A=J^T\boldsymbol\varepsilon_\perp^{-1}J
=\frac{1}{S^2-D^2}
\begin{pmatrix}S&iD\\-iD&S\end{pmatrix}.
\label{eq:extraordinary_operator}
\end{equation}
This form requires an invertible transverse dielectric tensor.
For a wall tangent $\mathbf t=J\mathbf n$,
Eq.~\eqref{eq:x_electric_reconstruction} gives
$\mathbf t\cdot\mathbf E_\perp
=i\mathbf n\cdot A\nabla_\perp\psi_{\mathrm X}/
(\omega\varepsilon_0)$. The conducting boundary condition is therefore
\begin{equation}
\mathbf n\cdot A\nabla_\perp\psi_{\mathrm X}=0
\quad\text{on }\partial\Omega.
\label{eq:x_boundary}
\end{equation}
It reduces to $\partial_n\psi_{\mathrm X}=0$ in vacuum,
where $A=I$ and the vacuum TE problem is recovered. Its solutions,
$\psi_{\mathrm X}^{mn}=\cos(m\pi x/L_x)\cos(n\pi y/L_y)$
with $m,n\geq0$ and $(m,n)\neq(0,0)$, have the same cutoff
frequencies as in Eq.~\eqref{eq:vacuum_tm}, and
Eq.~\eqref{eq:x_electric_reconstruction} gives
$\mathbf E_\perp=(i/\omega\varepsilon_0)J\nabla_\perp H_z$.
The bottom row of Fig.~\ref{fig:vacuum_fields} shows the three
lowest, TE$_{10}$, TE$_{01}$ and TE$_{11}$; TE$_{10}$, at
$9.99$ GHz, is the fundamental mode of the guide. The electric field
runs along the contours of $H_z$ and meets the walls at right
angles, as required by $\mathbf n\times\mathbf E=0$. TE$_{10}$
and TE$_{01}$ carry their largest electric field along a line
through the centre of the guide, whereas the TE$_{11}$ electric
field vanishes there. Since the plasma acts on the electric field,
these patterns, not those of $H_z$, determine how strongly each
X mode responds to the central density peak. 

At fixed real frequency the lossless tensor is
Hermitian. The calculation is restricted to
\begin{equation}
\omega>\omega_R^{\max}
=\frac{\omega_c}{2}
+\sqrt{\frac{\omega_c^2}{4}+\max_{\Omega}\omega_p^2},
\label{eq:upper_branch}
\end{equation}
where $S\pm D>0$ throughout the cross-section and the tensor
coefficient $A$ of Eq.~\eqref{eq:extraordinary_operator} is positive definite. Unlike the O-mode potential, $A$ retains
its dependence on the unknown frequency through $S$ and $D$. The X-mode
problem is consequently nonlinear: an eigenvalue
$\lambda_k(\omega)$ of the fixed-frequency operator is a
physical solution only when
$\lambda_k(\omega)=\omega^2/c^2$.

\section{Hybrid VQE--plasma solution algorithm}
\label{sec:algorithm}

\subsection{Encoding and inner variational solve}

We use a cell-centred $N_x\times N_y$ grid, with
$N_x=2^{n_x}$, $N_y=2^{n_y}$ and spacings
$\Delta x=L_x/N_x$, $\Delta y=L_y/N_y$. The samples are
amplitude-encoded on $n=n_x+n_y$ qubits. For each direction $t\in\{x,y\}$, the
discrete negative Laplacian is represented by the
$N_t\times N_t$ matrices
\begin{equation}
T_{t,\mathrm D}=\frac{1}{\Delta t^2}
\begin{pmatrix}
 3  & -1 & 0      & \cdots & 0 \\
-1  &  2 & -1     & \ddots & \vdots \\
 0  & -1 & \ddots & \ddots & 0 \\
\vdots & \ddots & \ddots & 2 & -1 \\
 0 & \cdots & 0 & -1 & 3
\end{pmatrix},
\qquad
T_{t,\mathrm N}=\frac{1}{\Delta t^2}
\begin{pmatrix}
 1  & -1 & 0      & \cdots & 0 \\
-1  &  2 & -1     & \ddots & \vdots \\
 0  & -1 & \ddots & \ddots & 0 \\
\vdots & \ddots & \ddots & 2 & -1 \\
 0 & \cdots & 0 & -1 & 1
\end{pmatrix},
\label{eq:oned_laplacians}
\end{equation}
where $\mathrm D$ and $\mathrm N$ denote homogeneous
Dirichlet and Neumann boundary conditions, respectively.
 The two-dimensional vacuum operators are
\begin{equation}
\begin{aligned}
M_{\rm TM}&=I_{N_y}\otimes T_{x,\mathrm D}
             +T_{y,\mathrm D}\otimes I_{N_x},\\
M_{\rm TE}&=I_{N_y}\otimes T_{x,\mathrm N}
             +T_{y,\mathrm N}\otimes I_{N_x},
\end{aligned}
\label{eq:vacuum_matrices}
\end{equation}
where $I_{N_t}$ is the identity matrix of dimension $N_t$.
The O-mode matrix is $M=M_{\rm TM}+V_p$, with
$(V_p)_{ij,ij}=\omega_p^2(x_i,y_j)/c^2$. The vacuum
Kronecker sum is separable; a general transverse density
profile need not preserve that separation.
For X modes, forward-difference gradient
blocks $G_x,G_y$ form $G=(G_x^T,G_y^T)^T$, and the
fixed-frequency matrix is $H(\omega)=G^\dagger A(\omega)G$.
Here $A$ denotes the block matrix of sampled tensor coefficients;
the discrete gradient and its adjoint implement the natural
wall condition. This construction preserves Hermiticity.
To represent complex X-mode states with a real circuit, we use
\begin{equation}
K_{\rm X}(\omega)=
\begin{pmatrix}\operatorname{Re}H&-\operatorname{Im}H\\
\operatorname{Im}H&\operatorname{Re}H\end{pmatrix},
\qquad \psi=u+iv,
\label{eq:real_embedding}
\end{equation}
where $(u^T,v^T)^T$ is the real circuit state. This requires
$n+1$ qubits. Below, $K$ denotes either $M$ or $K_{\rm X}$.

Starting from $|0\rangle^{\otimes n_q}$, each ansatz layer applies
one $R_y$ rotation to every qubit followed by a nearest-neighbour
CX chain, with controls $q$ and targets $q+1$ in increasing
order. Each angle is independently parameterized. The layer count is
$L_k=L_0+k$, giving $n_qL_k$ parameters, where $n_q=n$ for O modes
and $n_q=n+1$ for X modes. The reported runs use $L_0=8$ for the vacuum TM modes, $L_0=12$ for the
Gaussian O modes, and $L_0=16$ for X modes $k=0,1$ and $L_0=12$ for $k=2$
(Table~\ref{tab:modes}). The density-scan points use $L_0=8$ for the O modes
at the intermediate density and $L_0=24$ for the X modes at nonzero density. Depth and qubit count are independent choices: increasing
depth can improve expressiveness but also complicate local
optimization. No particular depth guarantees representation
of the target state.
The normalized trial state $|w(\theta)\rangle$ minimizes
\begin{equation}
C_k(\theta;K)=\langle w(\theta)|K|w(\theta)\rangle
+\beta\sum_{s\in\mathcal D_k}
|\langle s|w(\theta)\rangle|^2.
\label{eq:variational_objective}
\end{equation}
The deflation set $\mathcal D_k$ penalizes lower states
\cite{higgott2019variational}. For exact lower eigenstates,
a common penalty must satisfy $\beta>\lambda_k-\lambda_j$
for every excluded mode $j$ to place those states above the
target in the penalized spectrum. Approximate deflation states
do not provide the same guarantee. For O modes it contains the
previously selected VQE states. Because $H(\omega)$ changes with frequency, VQE states of the lower
modes, each optimized at its own frequency, cannot serve as
deflation vectors at the other frequencies visited by the search.
The lower eigenvectors are therefore obtained by exact classical
diagonalization of $H(\omega)$ at each trial frequency.

For the O-mode operator, the vacuum stencil admits a compact
Pauli/shift representation \cite{ewe2022waveguide,sato2021variational},
\begin{equation}
\langle M\rangle=c_0+
\sum_{\ell=1}^{8}\langle U_\ell^\dagger H_\ell U_\ell\rangle
+\langle V_p\rangle,
\qquad c_0=\frac{2}{\Delta x^2}+\frac{2}{\Delta y^2}.
\label{eq:measurement_objective}
\end{equation}
Here the simple Pauli-operator combinations $H_\ell$ include
the appropriate directional spacing factors, while
$U_{1,2}=I$, $U_{3,4,5}=V$ and $U_{6,7,8}=W$, with
$V=I_{N_y}\otimes P_{n_x}$ and $W=P_{n_y}\otimes I_{N_x}$.
The cyclic shift is $P_n|j\rangle=|(j+1)\bmod 2^n\rangle$.
The diagonal potential contributes
$\langle V_p\rangle=\sum_{ij}(V_p)_{ij,ij}|w_{ij}|^2$.
In a quantum implementation, circuit expectation values and
overlap estimates are returned to the classical optimizer,
which updates $\theta$ and repeats state preparation. This
eight-term stencil structure is not assumed for the tensor
X-mode operator. 

We use L-BFGS-B for the deterministic statevector objectives
\cite{byrd1995limited}, supplying the analytic gradient of
Eq.~\eqref{eq:variational_objective} obtained by adjoint
differentiation of the statevector through the circuit. Random starts sample each angle uniformly from $[-\pi,\pi]$. 

\subsection{Ordinary-mode workflow and acceptance}

The O modes are computed sequentially, with each accepted
state included in the deflation penalty for subsequent
modes. The optimized state represents the normalized
longitudinal electric field $E_z$ on the computational grid,
while its expectation value of the original operator,
excluding deflation penalties, determines the cutoff
frequency:
\begin{equation}
f_k=\frac{c}{2\pi}\sqrt{\widehat\lambda_k}.
\end{equation}
The accuracy of the field is assessed separately through
the eigenpair residual, since an accurate frequency alone
does not guarantee an accurate mode profile.

A state is accepted as an O mode if its raw energy is finite and
positive, its squared overlaps with the stored lower modes do not
exceed $0.01$, and its relative eigenpair residual,
Eq.~\eqref{eq:o_residual}, does not exceed $5\%$. These checks do
not prove that the lowest remaining mode has been found. They are
applied as rejection criteria: a candidate that fails any of them
is discarded and not entered into the deflation history, and the
mode is retried from a fresh random start, up to five attempts,
with the ansatz depth increased if the attempts are exhausted.

\subsection{Extraordinary-mode frequency search}

For each trial frequency, the plasma model supplies
$S$, $D$ and $A$ to the matrix assembly, and the inner VQE
returns a penalty-free estimate $\widehat\lambda_k(\omega)$.
The outer calculation seeks a zero of
\begin{equation}
g_k(\omega)=c\sqrt{\lambda_k(\omega)}-\omega,
\qquad
\widehat g_k(\omega)=c\sqrt{\widehat\lambda_k(\omega)}-\omega.
\label{eq:selfconsistency}
\end{equation}
The frequency is held fixed throughout each inner solve.
On the interval in Eq.~\eqref{eq:upper_branch}, the exact
ordered eigenvalues decrease with frequency, so $g_k$ is
strictly decreasing. We seek endpoints with
$\widehat g_k(\omega_\ell)>0$ and
$\widehat g_k(\omega_u)\leq0$, keeping the entire bracket above
$\omega_R^{\max}$. The lower endpoint is initialized above
both this cutoff and the corresponding vacuum frequency.
An upper candidate is $c\sqrt{\widehat\lambda_k(\omega_\ell)}$;
its sign is checked explicitly, and the endpoint is increased
if necessary.

Bisection updates the appropriate endpoint after each inner
solve. The stopping condition is
$(\omega_u-\omega_\ell)/\omega_u<1\times10^{-7}$, with at most
25 bisection steps. A final solve at the bracket midpoint
reconstructs the complex field using Eq.~\eqref{eq:real_embedding}.
Acceptance additionally requires a nonlinear field residual
below $0.01$ and squared overlap with the constant state below
$10^{-3}$. Algorithm~\ref{alg:hybrid} summarizes the
complete procedure for both polarizations.

\begin{algorithm}[htbp]
\caption{Hybrid cutoff-mode calculation}
\label{alg:hybrid}
\begin{algorithmic}[1]
\Require Density, geometry, polarization, target mode $k$ and budgets
\State Define ansatz and deflation set; use Eq.~\eqref{eq:variational_objective}
\If{O mode}
  \State Assemble $M$ once from the prescribed density
  \State Optimize from multiple starts; select the lowest screened objective
  \State Recover raw $\widehat\lambda_k$, frequency and normalized $E_z$
\Else
  \State Establish a sign-changing bracket above $\omega_R^{\max}$
  \While{bracket tolerance is unmet and budget remains}
    \State Set $\omega=(\omega_\ell+\omega_u)/2$
    \State Plasma model: evaluate $A(\omega)$ and assemble $H(\omega)$
    \State Inner VQE: optimize $K_{\rm X}(\omega)$ at fixed $\omega$
    \State Return raw $\widehat\lambda_k(\omega)$ to the frequency search
    \State Update the bracket using the sign of $\widehat g_k(\omega)$
  \EndWhile
  \State If the bracket tolerance is unmet, report failure and stop
  \State Re-solve at the midpoint and reconstruct normalized $H_z$
\EndIf
\State Check residuals and overlaps independently of optimizer termination
\State Evaluate acceptance criteria and record diagnostics in either case
\end{algorithmic}
\end{algorithm}

\section{Numerical results and validation}
\label{sec:results}

\subsection{Numerical setup and reference solutions}

O-mode calculations use a $16\times8$ grid and seven spatial qubits.
X-mode calculations use an $8\times8$ grid, six spatial qubits and
one additional qubit for the real embedding. Optimizer settings, ansatz depths and
acceptance criteria are given in Sec.~\ref{sec:algorithm}.

We quantify frequency accuracy using the relative error
\begin{equation}
\epsilon_f=
\frac{|f_{\mathrm{VQE}}-f_{\mathrm{ref}}|}
     {f_{\mathrm{ref}}},
\label{eq:frequency_error}
\end{equation}
where $f=\omega/(2\pi)$ and $f_{\mathrm{ref}}$ is the classical
reference frequency.  Since $f\propto\sqrt{\lambda}$, a small relative
error in the eigenvalue produces approximately half that
relative error in the frequency.

The VQE and classical reference use the same discrete operator.
Their agreement therefore measures how accurately VQE solves
the discretized problem. For TM$_{11}$ and TM$_{21}$, the
analytical vacuum cutoffs of Eq.~\eqref{eq:vacuum_tm} are 18.0153 and 24.9827 GHz,
respectively, whereas the discrete references in
Table~\ref{tab:modes} are 17.926444 and 24.822487 GHz.
The difference is a discretization effect; continuum
accuracy requires grid refinement.

For the discrete O-mode matrix $M$ and trial state $\psi$, we use
\begin{equation}
r_{\mathrm O}=\frac{\|M\psi-\lambda_R\psi\|_2}
{|\lambda_R|\,\|\psi\|_2},
\qquad \lambda_R=\frac{\psi^\dagger M\psi}{\psi^\dagger\psi}.
\label{eq:o_residual}
\end{equation}
The corresponding X-mode residual is defined in
Eq.~\eqref{eq:x_residual}. 

The sensitivity of the computed cutoff frequencies to
parameter initialization was assessed by repeating the
variational optimization with independent initializations
under otherwise identical numerical conditions. The standard
deviation of the frequencies obtained from accepted solutions
was used to quantify the initialization-induced variability.
For all configurations examined, this variability remained
smaller than the marker size in Figs. \ref{fig:o_density_scan} and \ref{fig:x_density_scan}. Error bars are therefore omitted for clarity.

\subsection{Ordinary modes with a Gaussian plasma density profile}

The Gaussian density profile produces mode-dependent shifts through the
density--field overlap. The three classical O-mode frequencies increase
from $(17.926,24.822,30.871)$ GHz in vacuum to
$(27.574,30.845,35.886)$ GHz in plasma. The corresponding VQE frequency
errors are $4.3\times10^{-5}\%$, $1.4\times10^{-4}\%$ and
$5.9\times10^{-4}\%$, with field residuals of $0.34\%$, $0.43\%$
and $0.93\%$ (Table~\ref{tab:modes}).
The unequal shifts reflect the different spatial overlaps of the modes with the Gaussian density profile.

\begin{table}[htbp]
  \centering
  \caption{Reference and VQE frequencies, relative frequency errors, and
  relative field residuals for vacuum TM
  modes and Gaussian-plasma O and X modes. Field residuals use
  Eq.~\eqref{eq:o_residual} for vacuum TM and O modes and
  Eq.~\eqref{eq:x_residual} for X modes.
  $L_k$ is the number of ansatz layers and the seed identifies the
  random start, so each row is reproducible. Every row satisfies the
  acceptance criteria of Sec.~\ref{sec:algorithm} and was selected
  from several random starts.
}
  \label{tab:modes}
  \begingroup
  \small
  \setlength{\tabcolsep}{3pt}
  \begin{tabular}{lrrrrrrr}
    \toprule
    Case & $k$ & \shortstack{Reference\\(GHz)}
      & \shortstack{VQE\\(GHz)}
      & \shortstack{Frequency\\error (\%)}
      & \shortstack{Field\\residual (\%)}
      & \shortstack{Layers\\$L_k$}
      & Seed \\
    \midrule
    Vacuum TM & 0 & 17.926444 & 17.926444 & $6.13\times10^{-7}$ & 0.056 &  8 & 22000 \\
    Vacuum TM & 1 & 24.822487 & 24.822487 & $2.75\times10^{-7}$ & 0.030 &  9 & 22001 \\
    Vacuum TM & 2 & 30.871285 & 30.871285 & $1.94\times10^{-8}$ & 0.005 & 10 & 22002 \\
    \midrule
    Gaussian O & 0 & 27.573631 & 27.573642 & $4.28\times10^{-5}$ & 0.342 & 12 & 524000 \\
    Gaussian O & 1 & 30.845277 & 30.845319 & $1.38\times10^{-4}$ & 0.426 & 13 & 524001 \\
    Gaussian O & 2 & 35.886094 & 35.886306 & $5.89\times10^{-4}$ & 0.933 & 14 & 910001 \\
    \midrule
    Gaussian X & 0 & 10.135508 & 10.135524 & $1.57\times10^{-4}$ & 0.750 & 16 & 70164 \\
    Gaussian X & 1 & 15.025452 & 15.025463 & $7.7\times10^{-5}$ & 0.453 & 17 & 71165 \\
    Gaussian X & 2 & 17.971725 & 17.971741 & $9.2\times10^{-5}$ & 0.319 & 14 & 72120 \\
    \bottomrule
  \end{tabular}
  \endgroup
\end{table}

\begin{figure}[htbp]
  \centering
  \includegraphics[width=\linewidth]{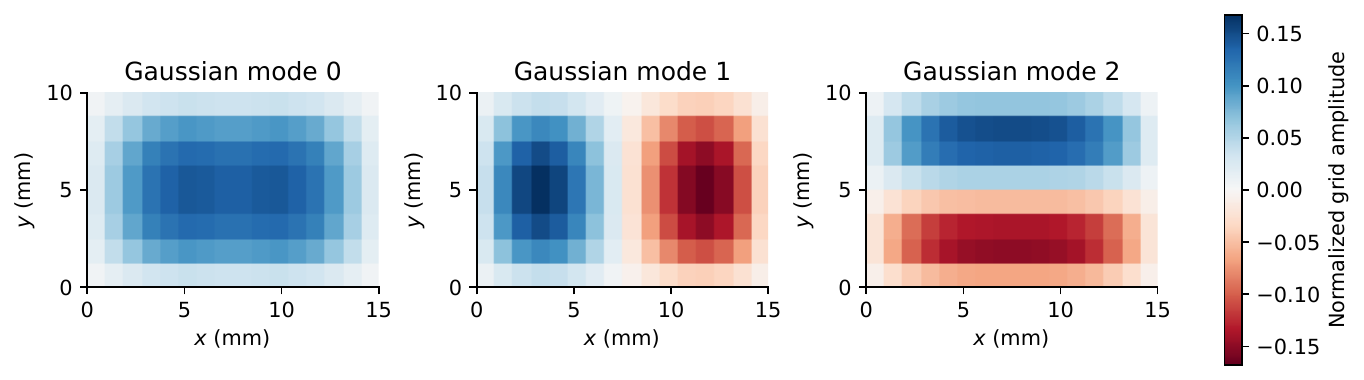}
  \caption{Gaussian O-mode grid amplitudes on the $16\times8$
  grid, with arbitrary global sign and discrete unit
  normalization. }
  \label{fig:ordinary_fields}
\end{figure}

Figure~\ref{fig:ordinary_fields} shows the normalized variational
fields. Their amplitudes represent discrete state coefficients,
not absolute electromagnetic field strengths. Field accuracy is
assessed independently through the residuals below.

\begin{figure}[htbp]
  \centering
\includegraphics[width=0.85\linewidth]{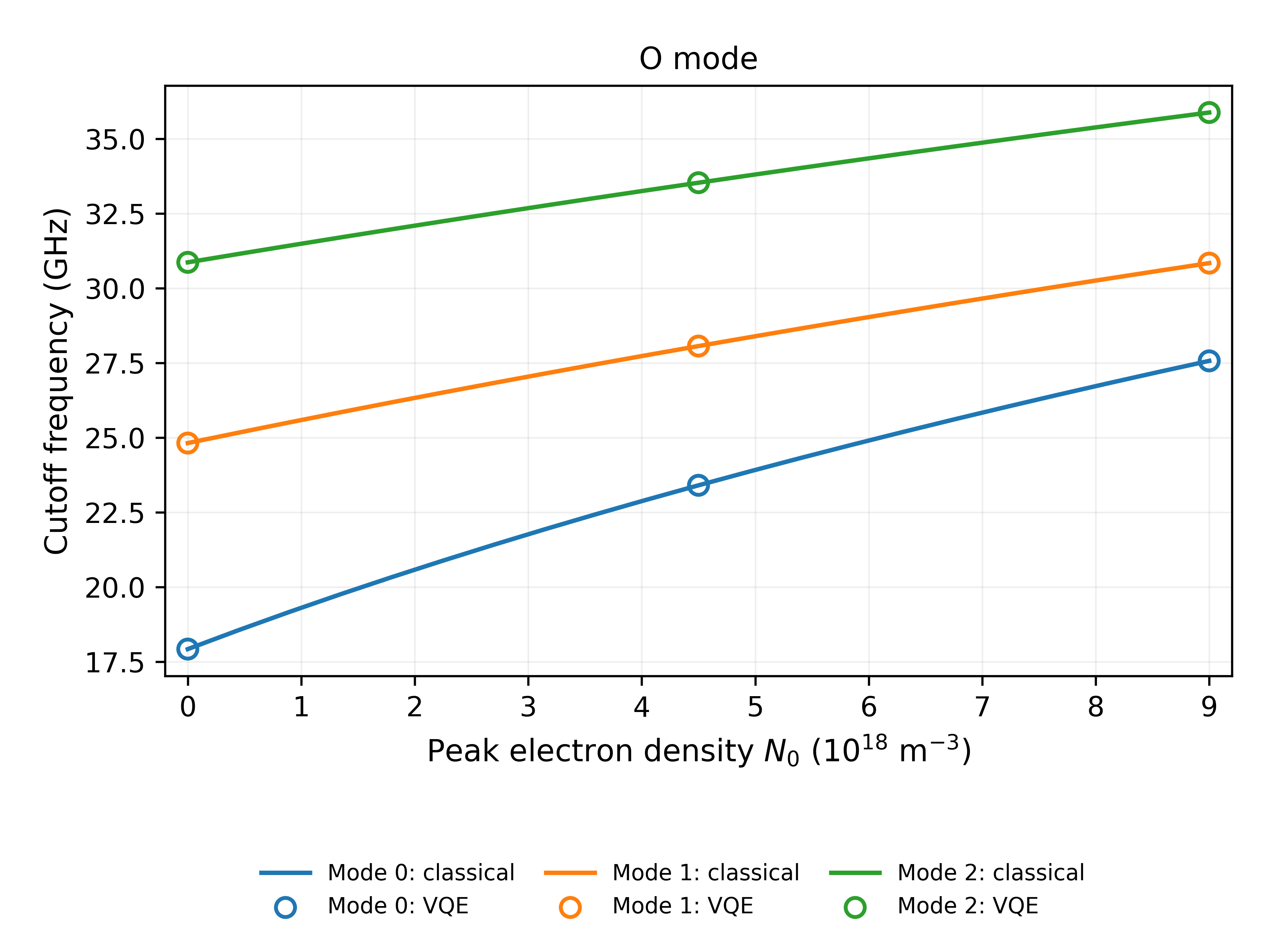}
  \caption{O-mode cutoff frequencies of the first three modes as
  functions of the peak electron density $N_0$ of the Gaussian
  profile in Eq.~\eqref{eq:density}, on the $16\times8$ grid.
  Lines: classical diagonalization of the discrete operator.
  Markers: VQE solutions at selected densities. The $N_0=0$ values
  are the discrete vacuum TM$_{11}$, TM$_{21}$ and TM$_{12}$
  cutoffs. Error bars associated with initialization variability
are smaller than the plotting symbols and are omitted
for clarity.}
  \label{fig:o_density_scan}
\end{figure}

Figure~\ref{fig:o_density_scan} follows the same three branches
as the peak density is increased from zero to
$9\times10^{18}\,\mathrm{m}^{-3}$, with the shape of the profile in
Eq.~\eqref{eq:density} held fixed. The solid curves are classical
diagonalizations of the discrete operator $M=M_{\rm TM}+V_p$;
the markers are VQE solutions at $N_0=0$, $4.5\times10^{18}$ and
$9\times10^{18}\,\mathrm{m}^{-3}$. At zero density the branches
start at the discrete vacuum TM$_{11}$, TM$_{21}$ and TM$_{12}$
frequencies of Table~\ref{tab:modes}, and at the highest density
they reach the plasma values discussed above. At the intermediate
density the classical references are $(23.408,28.069,33.536)$ GHz.
At all three densities the VQE markers lie on the
classical branches within the marker size. At the intermediate
density the VQE frequencies are $(23.408624,28.069008,33.536952)$
GHz, with frequency errors of $1.2\times10^{-3}\%$,
$9.0\times10^{-5}\%$ and $1.9\times10^{-3}\%$, and field residuals
of $1.90\%$, $0.46\%$ and $1.32\%$.

\subsection{Extraordinary modes}

The three classical reference frequencies are
$(10.135508, 15.025452, 17.971725)$ GHz.
VQE frequency errors remain below $2\times10^{-4} \%$
(Table~\ref{tab:modes}).
Absolute overlaps between normalized classical and variational
states exceed $0.999999$.

\begin{figure}[htbp]
  \centering
  \includegraphics[width=\linewidth]
    {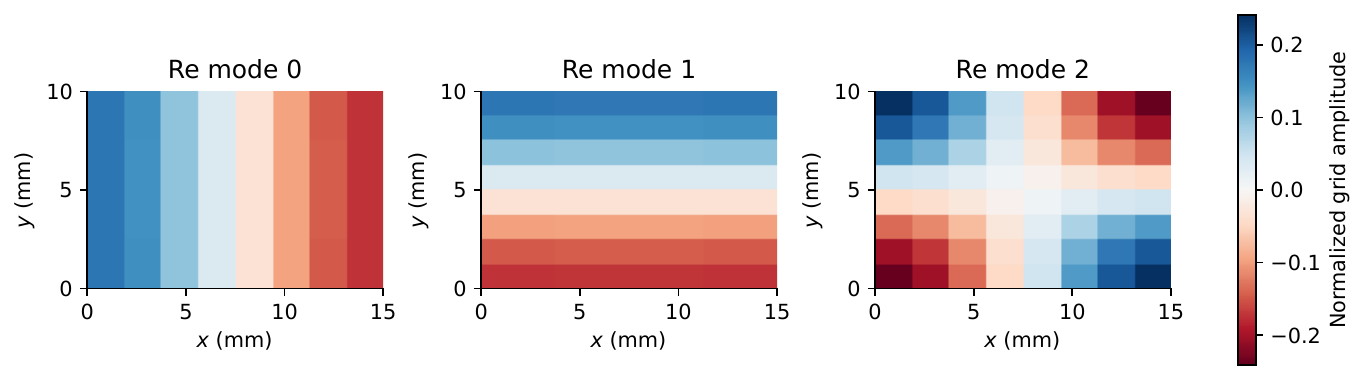}
  \caption{Real parts of normalized X-mode fields.
  Imaginary components are omitted from this visualization.}
  \label{fig:extraordinary_real_fields}
\end{figure}

Field accuracy is measured by the nonlinear residual
\begin{equation}
r_{\mathrm{field}}=
\frac{\|H(\omega)\psi-(\omega^2/c^2)\psi\|_2}
     {(\omega^2/c^2)\|\psi\|_2}.
\label{eq:x_residual}
\end{equation}
For the reported fields,
$r_{\mathrm{field}}=(0.750, 0.453, 0.319)\%$, so all three modes
satisfy the $1\%$ acceptance tolerance. The real parts of the
corresponding states are shown in
Fig.~\ref{fig:extraordinary_real_fields}.

\begin{figure}[htbp]
  \centering
\includegraphics[width=0.75\linewidth]{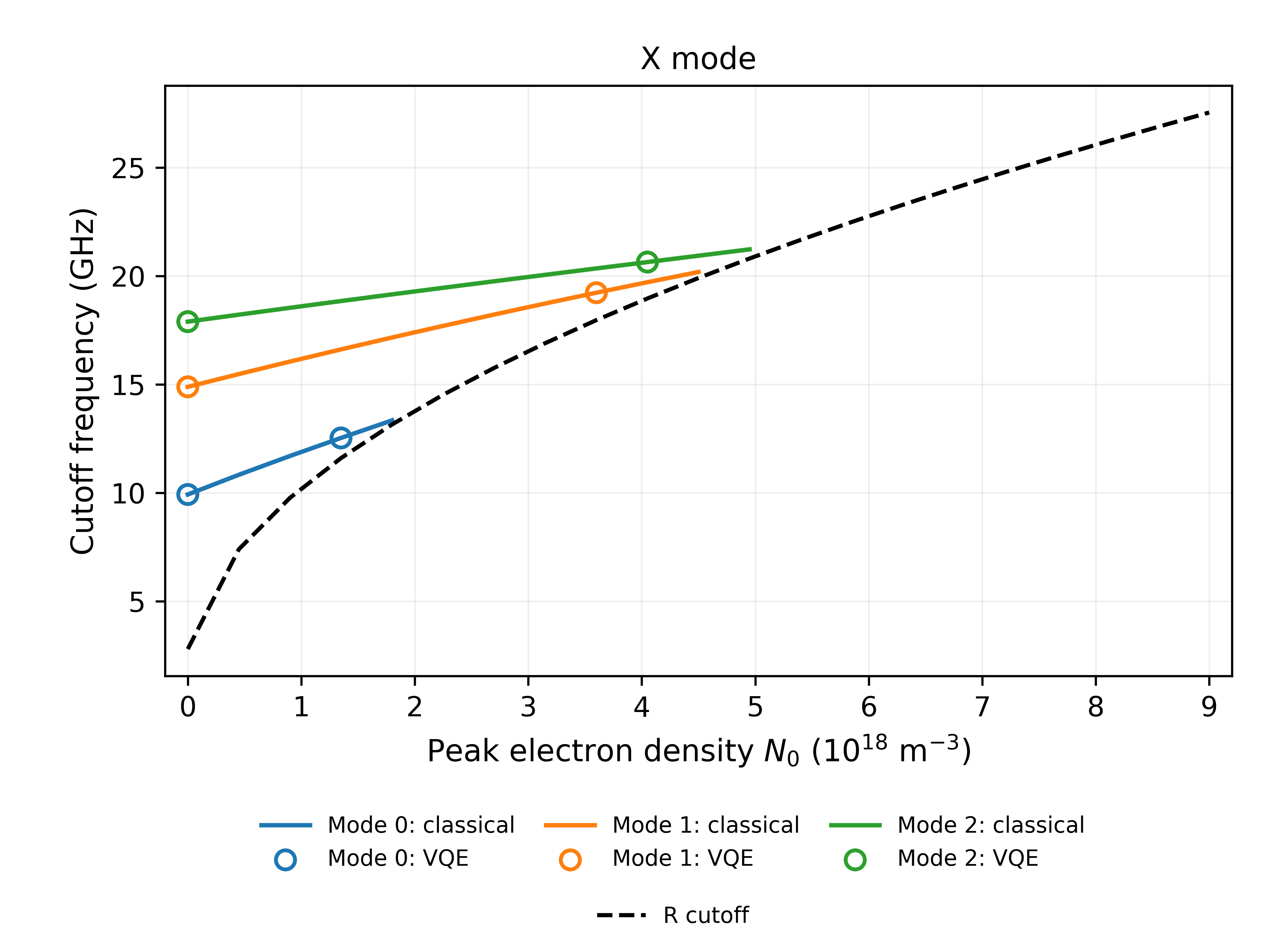}
  \caption{Self-consistent X-mode cutoff frequencies of the first
  three modes as functions of the peak electron density $N_0$,
  for $B_0=0.1$ T. Lines: classical reference. Markers: VQE solutions at selected
  densities. Dashed: lower bound $\omega_R^{\max}/2\pi$ of the
  admissible frequency interval, Eq.~\eqref{eq:upper_branch}. Error bars associated with initialization variability
are smaller than the plotting symbols and are omitted
for clarity.}
  \label{fig:x_density_scan}
\end{figure}

The case $N_0=10^{17}\,\mathrm{m}^{-3}$ is a weak perturbation:
$f_p\approx2.8$ GHz at the density peak, and the largest
eigenvalue of $A$ at the computed frequencies is only $\approx1.1$. Figure~\ref{fig:x_density_scan} therefore extends the X-mode
calculation over a range of peak densities. Each classical
point is a solution of
Eq.~\eqref{eq:selfconsistency}, and the dashed curve is the
lower bound $\omega_R^{\max}/2\pi$ of Eq.~\eqref{eq:upper_branch},
evaluated at the largest sampled density. At $N_0=0$ it reduces to
the electron cyclotron frequency $f_{ce}=2.80$ GHz. At zero
density the three branches start at the discrete vacuum
TE$_{10}$, TE$_{01}$ and TE$_{11}$ cutoffs, $(9.929,14.893,17.900)$
GHz on the $8\times8$ grid. VQE solutions are shown at $N_0=0$
and at $N_0=(1.35,3.60,4.05)\times10^{18}\,\mathrm{m}^{-3}$ for
modes 0, 1 and 2, respectively. At these densities the classical references are
$(12.536723,19.234235,20.647433)$ GHz and the VQE frequencies
agree with them to every digit shown, the relative frequency
errors being $(1.6,1.2,0.36)\times10^{-8}\%$ with field residuals
$(0.0066,0.0046,0.0021)\%$.

\subsection{Scaling with grid size}
\label{sec:grid_scaling}

The results above use one grid per polarization. To separate the
variational error from the spatial discretization error, and to see
how each changes as the register grows, we repeated the O-mode
calculation on six grids, from $4\times4$ to $32\times16$ cells in the
same $15\times10$~mm guide. Successive grids double one dimension,
alternating between $x$ and $y$, so the register grows from four to
nine spatial qubits in steps of one; the $16\times8$ grid of
Table~\ref{tab:modes} is the seven-qubit case. On each grid we ran
ten independent sequences for $k=0,1,2$ in vacuum and in the Gaussian
profile at $N_0=9\times10^{18}\,\mathrm{m^{-3}}$, using exact
statevector simulation with the protocol of
Sec.~\ref{sec:algorithm} and a fixed depth, $L_k=8+k$ in vacuum and
$L_k=12+k$ in plasma, on every grid.

Two references are used. The first is the classical reference
$f_{\mathrm{ref}}$ of Eq.~\eqref{eq:frequency_error}, obtained by
dense diagonalization of the same discrete matrix that the VQE
minimizes on each grid. Its difference from $f_{\mathrm{VQE}}$
isolates the variational error. The second is a fixed fine-grid
reference $f_{\mathrm{fine}}$, from sparse diagonalization on a
$256\times128$ grid, which approximates the continuum cutoff. In
vacuum it lies within $0.4$~MHz ($0.002\%$) of the analytical
TM$_{11}$ value of Eq.~\eqref{eq:vacuum_tm}, and for the Gaussian
mode~0 the change from the $128\times64$ grid implies a remaining
discretization error of about $0.3$~MHz. Both quantities are well
below the differences discussed here.

\begin{table}[htbp]
  \centering
  \caption{Lowest Gaussian O mode ($N_0=9\times10^{18}\,\mathrm{m^{-3}}$)
  across grid sizes, ten sequences per grid. $f_{\mathrm{ref}}$ is the
  classical cutoff of the same discrete operator and
  $f_{\mathrm{fine}}=27.663116$~GHz is the $256\times128$ reference.
  $f_{\mathrm{VQE}}$ is the median over accepted states.}
  \label{tab:grid_scaling}
  \small
  \begin{tabular}{ccrrr}
    \toprule
    Grid & Qubits & $f_{\mathrm{ref}}$ (GHz)
         & $|f_{\mathrm{VQE}}-f_{\mathrm{ref}}|$ (kHz)
         & $|f_{\mathrm{VQE}}-f_{\mathrm{fine}}|$ (MHz) \\
    \midrule
    $4\times4$   & 4       & 26.744324 & $4.5\times10^{-6}$ & 918.8 \\
    $8\times4$   & 5       & 27.239029 & $1.6\times10^{-4}$ & 424.1 \\
    $8\times8$   & 6       & 27.513817 & 3.9                & 149.3 \\
    $16\times8$  & 7       & 27.573631 & 98                 &  89.4 \\
    $16\times16$ & 8       & 27.627981 & 1365               &  33.8 \\
    $32\times16$ & $9$ & 27.641579 & 1333               &  20.2 \\
    \bottomrule
  \end{tabular}
\end{table}

Table~\ref{tab:grid_scaling} shows the two errors moving in opposite
directions. The error $|f_{\mathrm{VQE}}-f_{\mathrm{fine}}|$ falls by a factor of about $4.4$ for every two added qubits
on the finer grids. This column is almost entirely discretization error. The variational
error $|f_{\mathrm{VQE}}-f_{\mathrm{ref}}|$ rises
by more than eight orders of magnitude, from $4.5\times10^{-3}$~Hz on
four qubits to $1.4$~MHz on eight. It remains the smaller of the two
throughout: by a factor of about 900 on the seven-qubit grid used in
Table~\ref{tab:modes}, and by factors of 25 and 15 on eight and nine
qubits.

\begin{figure}[htbp]
  \centering
  \includegraphics[width=\linewidth]{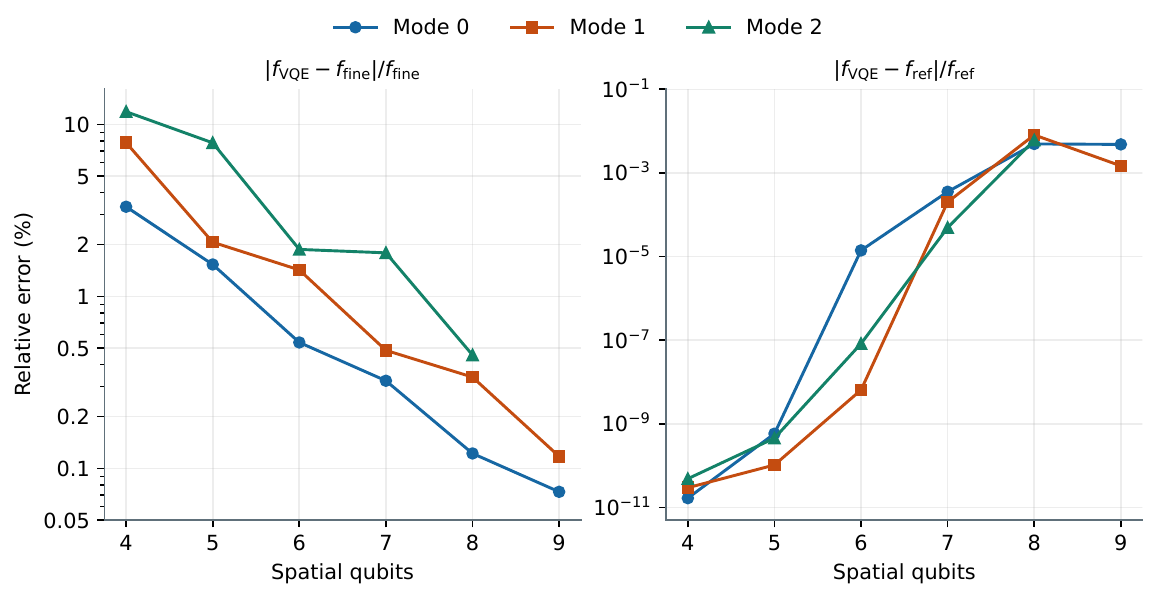}
  \caption{Relative frequency error of the median VQE cutoff for the
  lowest three O modes in the Gaussian profile with
  $N_0=9\times10^{18}\,\mathrm{m^{-3}}$, against the number of spatial
  qubits. Left: error with respect to the $256\times128$ classical
  reference $f_{\mathrm{fine}}=(27.663116, 30.995811, 36.540562)$~GHz,
  which contains both discretization and variational error. Right:
  error with respect to the classical reference $f_{\mathrm{ref}}$ of
  the same grid, which isolates the variational error.}
  \label{fig:grid_comparison}
\end{figure}

Figure~\ref{fig:grid_comparison} separates the two contributions. The
left panel shows that a VQE cutoff can be brought to within $0.1\%$
of the fine-grid reference, and to $0.073\%$ for the lowest mode on
nine qubits. The right panel shows the variational error alone: below
$10^{-9}\%$ on four and five qubits, it rises to
$(4.9, 8.1, 6.1)\times10^{-3}\%$ for modes 0--2 on eight qubits, yet
remains 15 to 79 times smaller than the error with respect to
$f_{\mathrm{fine}}$ on the largest grids. The accuracy of the VQE cutoff
relative to the continuum is therefore set by the grid, not by the
variational solve, although the gap narrows as the register grows.

\section{Discussion}
\label{sec:discussion}

The three regimes treated here---vacuum, the O sector and the X
sector---are solved by one discretized operator family on one encoding,
and differ only in the coefficient the stencil carries: absent, diagonal,
or a frequency-dependent Hermitian tensor. The significance of the X-mode
result is therefore not that a particular branch was recovered, but that
neither the qubit encoding nor the ansatz had to change when the material
response became anisotropic and frequency dependent. Only the assembly of
the operator and the structure of the outer loop did. 

The X-mode states of Table~\ref{tab:modes} are not single runs. Each
is the one with the lowest field residual among several independent
random starts that met the $1\%$ residual tolerance; the selection
uses only the variational state and the operator, not the classical
eigenvector. Single starts often fail: for X mode~0, one start in
eight met the tolerance at both $L_0=12$ and $L_0=16$, and for mode~1
four and six in eight. Raising the depth improved the best attainable
state, from $0.98\%$ to $0.75\%$ for mode~0, without improving the
per-start success rate, which is the signature of a landscape holding
many poor local minima rather than of an ansatz unable to represent
the target. Depth and number of starts are therefore not
interchangeable: depth sets how good the best attainable state is,
while the number of starts sets how likely any single run is to find
it. Because every start runs its own frequency search, the number of
starts also multiplies the cost of each reported mode.
The density-scan points of Fig.~\ref{fig:x_density_scan} indicate how
much room initialization leaves: started from a previously accepted
vacuum VQE state and run at $L_0=24$, each reached a residual below
$0.007\%$ from two starts, where sixteen random starts at the
tabulated operating point ended at $0.750\%$. Depth, initialization
and density all differ between the two sets, so this is not a
controlled comparison; it does show that the per-start difficulty
measured at the tabulated point is not an intrinsic property of the
X-mode operator.

Two limitations bound the X-mode claims specifically. The deflation set is
built from classical eigenvectors of $H(\omega)$, so the excited X modes
test the variational representation and the frequency search, but not a
fully quantum deflation sequence. Replacing it is not a matter of
transferring the O-mode procedure: there the operator is fixed and one
converged VQE state per lower mode serves the whole solve, whereas $H$
depends on $\omega$, so the set is rebuilt at every frequency the
bisection visits. Separately, a complex-amplitude ansatz would avoid the real
embedding and its extra qubit, at the price of a circuit that must
represent relative phases. Neither choice is intrinsically cheaper, and a
comparison would have to hold depth, parameter count and measurement cost
fixed at a common accuracy.

The grid study of Sec.~\ref{sec:grid_scaling} separates the two errors
carried by a VQE cutoff. On the seven-qubit grid used for the O modes,
the variational error is about 900 times smaller than the
discretization error, so the frequencies of Table~\ref{tab:modes} are
limited by the grid rather than by the solver. This margin narrows as
the register grows: at fixed depth the variational error rises by more
than eight orders of magnitude between four and eight qubits, whereas
the discretization error falls only as the square of the spacing grid. A VQE cutoff can also lie
closer to the continuum value than the classical cutoff of the same
grid.

\section{Conclusions}
\label{sec:conclusions}

Taking as our starting point the variational quantum formulation of
Ewe et al.~\cite{ewe2022waveguide}, which computes the modes of a hollow
metallic waveguide by finite differences, we have extended it to the
cutoff modes of a guide filled with a cold, magnetized plasma with a
transverse density profile. At $k_z=0$ and axial magnetic field the problem separates into an
O sector, in which the density acts as a diagonal potential on $E_z$, and
an X sector governed by the full inverse transverse dielectric tensor
acting on $H_z$. For the X sector we derived the gyrotropic wall condition
$\mathbf n\cdot A\nabla_\perp\psi_{\mathrm X}=0$, implemented it through a
discrete operator $G^\dagger A G$ that preserves Hermiticity, and solved
the resulting nonlinear eigenproblem by bisection on a frequency bracket
above the R cutoff.

In noiseless statevector simulations the computed frequencies agree with
the classical references for the same discrete operator to within
$6\times10^{-4}\%$ and follow the classical branches across density scans. The
field residuals of those same states exceed their frequency errors by three to six orders of magnitude. Field residuals
therefore have to be reported alongside frequencies and overlaps in any
variational mode calculation, and ansatz depth has to be selected against
the residual. The reported states are the best of several random starts
with a low and mode-dependent per-start success rate, and that budget is
incurred again at every frequency the outer search visits, so it belongs
in any resource estimate for a nonlinear eigenproblem of this kind.

These results establish the accuracy and convergence behaviour of the
formulation in ideal simulations. On grids of four to nine qubits the
variational error remains below the spatial discretization error, so
the reported cutoffs are limited by the grid, but at fixed depth it
grows rapidly with the register. The results do not establish
continuum convergence of the variational solve, favourable scaling,
or any advantage over classical eigensolvers. The next steps are a fully variational X-mode deflation,
finite-shot and noise studies including the sign decisions of the
frequency search, gate and measurement resource estimates that account for
the multistart budget as well as the per-solve cost, initialization
strategies that raise the per-start success rate, grid refinement towards
the continuum limit, magnetic fields with $\omega_c$ comparable to the
mode frequencies, and nonzero $k_z$.

\section*{Credit authorship contribution statement}

\noindent
\textbf{J. M. S\'anchez Meli\'an:} Conceptualization, Methodology,
Software, Validation, Formal analysis, Investigation, Data curation,
Visualization, Writing -- original draft.\\
\textbf{G. Amor Roca:} Software, Investigation \&
editing.\\
\textbf{M. J. Mantsinen:} Supervision, Funding acquisition, Resources,
Writing -- review \& editing.\\
\textbf{E. Cabrera:} Supervision, Writing -- review \& editing.

\section*{Declaration of competing interest}

The authors declare that they have no known competing financial
interests or personal relationships that could have appeared to
influence the work reported in this paper.

\section*{Acknowledgements}

This work has been financially supported by the Ministry for Digital
Transformation and of Civil Service of the Spanish Government through
the QUANTUM ENIA project call -- Quantum Spain project, and by the
European Union through the Recovery, Transformation and Resilience Plan
-- NextGenerationEU within the framework of the Digital Spain 2026
Agenda. In addition, the work has been partly co-financed by grant PID2023-148038OB-I00 funded by MICIU/AEI/10.13039/501100011033/.

\section*{Data availability}

\begin{sloppypar}
The solver, the scripts that generate each figure and the recorded run
archives are available at
\url{https://github.com/Lyse9195/VQE\_Waveguide}. The reported calculations use
Python~3.12, Qiskit~2.4, NumPy~2.4 and SciPy~1.17.
\end{sloppypar}

\biboptions{sort&compress}
\bibliographystyle{elsarticle-num-names}
\bibliography{references}

\end{document}